\newif\ifcertkpreprint
\certkpreprinttrue
\ifcertkpreprint
\documentclass[sigconf,nonacm]{acmart}
\else
\documentclass[sigconf,review,anonymous]{acmart}
\fi

\setcopyright{none}
\renewcommand\footnotetextcopyrightpermission[1]{}
\acmConference[HPDC '27]{The 36th International Symposium on High-Performance Parallel and Distributed Computing}{June 7--10, 2027}{Atlanta, GA, USA}
\acmYear{2027}
\acmDOI{}
\acmISBN{}

\usepackage{xurl}

\usepackage{algorithm}
\usepackage{algorithmic}
\usepackage{amsmath}
\usepackage{mathtools}
\usepackage{amsthm}
\usepackage{tabularx}
\usepackage{booktabs}

\newcommand{\sysname}{\mbox{CertK}}

\graphicspath{{figures/}}

\begin{document}

\title[CertK: Distributed Certified Sparse-Attention Indexing]{CertK: Distributed Certified Indexing for Sharded Sparse Attention in Long-Context Language Models\ifcertkpreprint\else\texorpdfstring{\\Paper Type: Regular}{}\fi}

\author{Dongfang Zhao}
\affiliation{\institution{University of Washington Tacoma School of Engineering and Technology}\country{}}
\email{dzhao@uw.edu}

\begin{abstract}
In language models with dense attention, the cost per token grows with prompt length because each query reads the entire key-value cache. Sparse attention retrieves values for the highest-scoring keys, up to a budget of $k$ keys per query. When the cache spans multiple GPUs, any GPU could hold all $k$ keys. Consequently, vLLM collects $k$ candidates from every GPU, making communication grow linearly with the GPU count. We argue that a few scores from each GPU may yield a tight lower bound on the $k$-th highest score globally; if so, each GPU could omit candidates below this bound. We present \mbox{Certified Key Indexing} (\sysname), which applies the above idea to local screening and distributed selection. We demonstrate that distributed selection preserves the exact top~$k$ among the screened candidates. We have implemented \sysname\ in vLLM with fused \mbox{Triton} kernels and evaluate \sysname\ on two large language models (744B \mbox{GLM-5.1} and 671B \mbox{DeepSeek-V3.2}) and two HPC platforms (Chameleon TACC and NCSA DeltaAI). On one H100 GPU of Chameleon, \sysname\ outperforms \mbox{GLM-5.1}'s original indexer by $1.90\times$ while processing a 1M-token prompt. For \mbox{DeepSeek-V3.2}, \sysname\ matches DeepSeek Sparse~Attention in quality comparisons with eight baselines on three datasets (50 \mbox{PG-19} books, 503 \mbox{LongBench v2} questions, and 1,300 RULER prompts). On four DeltaAI nodes (16 GH200 GPUs), \sysname\ speeds up live 671B 1M-token vLLM prefill steps by $1.30\times$ and TTFT by $1.26\times$. Large-scale experiments on \mbox{128 GH200 GPUs} show that \sysname\ cuts per-GPU traffic by $39.3\times$ and selects keys $4.29\times$ faster than vLLM.
\end{abstract}



\maketitle

\section{Introduction}
\label{sec:intro}

Long-context language models adopt sparse attention to bound the cost of reading the key-value (KV) cache, although choosing the keys to read still requires scoring every cached key. In dense attention, every query reads the entire KV cache~\citep{vaswani2017attention,dao2022flashattention}, which makes the cost per token grow with the prompt length. This growth limits applications such as repository-level coding, multi-document analysis, and agentic reasoning, which extend prompts past 100K tokens. Production models therefore attach a trainable multi-head indexer to every layer, as DeepSeek Sparse Attention (DSA) does in 671B \mbox{DeepSeek-V3.2}~\citep{deepseek2025v32} and 744B \mbox{GLM-5.1}~\citep{glm2026glm5}. Because the main attention then reads only the $k=2048$ keys with the highest indexer scores, its cost per query stays constant as the prompt grows. However, the indexer scores every cached key with all of its heads, which makes key selection the part of attention whose cost still grows linearly with the prompt.

\begin{figure}[t]
\centering
\includegraphics[width=\columnwidth]{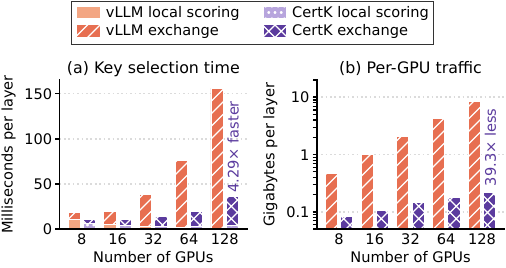}
\caption{Key selection for a 1M-token prompt.}
\label{fig:opener}
\end{figure}

Figure~\ref{fig:opener} shows that once the KV cache spans multiple GPUs, key selection also requires a candidate exchange whose volume grows linearly with the GPU count. To fit long contexts alongside the weights of 671B to 744B models, serving engines such as vLLM~\citep{kwon2023vllm} shard the KV cache by token position over $N$ GPUs with Decode Context Parallelism (DCP). Each GPU first scores the keys in its own shard with the indexer, a step that we call \emph{local scoring}. Because any GPU may hold all $k$ keys with the highest scores, each GPU then sends its own top $k$ keys to every other GPU and merges all $Nk$ candidates into the \emph{global top $k$}, a step that we call the \emph{candidate exchange}. Figure~\ref{fig:opener}(a) reports the \emph{key selection time}, which is the time of the two steps in one layer. Figure~\ref{fig:opener}(b) reports the \emph{per-GPU traffic}, which is the data that each GPU sends in the exchange of one layer. When the model processes a 1M-token prompt in chunks of 4096 tokens, the per-GPU traffic of vLLM for each chunk rises linearly with the GPU count to 8.5~GB on 128 GH200 GPUs, where the exchange takes 99.4\% of the key selection time. In contrast, local scoring still takes 58.9\% of the key selection time on 8 GPUs because each GPU scores a long shard of the 1M-token prompt. Both steps therefore matter on a few GPUs, whereas the exchange dominates on many GPUs.

Under DCP, the two steps (local scoring and the candidate exchange) have to be co-designed, because the candidates that local scoring keeps on each GPU are exactly what the exchange must send. Reducing local scoring work, as AttnEx~\citep{zhao2026attnex} and AttentionIndex~\citep{park2026attentionindex} do on a single GPU, leaves the exchange unchanged, because each GPU still keeps its $k$ best keys in case it holds the entire global top $k$. Pruning the exchange after local scoring, as classical distributed top-$k$ algorithms such as TPUT~\citep{cao2004tput} do, leaves local scoring unchanged, because these algorithms start from fully computed scores. Both steps shrink only if each GPU learns which of its keys can still enter the global top $k$ before it scores them with all indexer heads and before it sends them.

Because no GPU knows the global top $k$ before the exchange, co-designing the two steps requires each GPU to drop the keys below a lower bound on the lowest score in the global top $k$. We call this lowest score the \emph{global $k$-th score}. The closer the bound is to the global $k$-th score, the more keys each GPU drops. The simplest such bound is the largest of the $k$-th highest scores on the individual GPUs. We call it the \emph{single-scalar bound} because each GPU contributes only one number to it. However, DCP distributes the cache over the GPUs in round-robin order of small blocks of consecutive tokens and thereby spreads the global top $k$ almost evenly over all GPUs. Because each GPU holds only a small share of the global top $k$, its own $k$-th highest score lies far below the global $k$-th score. As a result, the single-scalar bound drops almost nothing: every GPU still keeps about $k$ candidates.

Our insight is that a few scores from each GPU may yield a lower bound much closer to the global $k$-th score. A quorum of size $m$ requires $m$ GPUs to reach a trial score cutoff $v$. Each GPU reports its $\lceil k/m \rceil$-th highest score for $m=1,2,4,\ldots,N$, sending only $\log_2 N+1$ scores per query in one all-gather. If a GPU's reported score reaches $v$, the GPU holds at least $\lceil k/m \rceil$ keys that score at least $v$. When $m$ GPUs meet this condition, these GPUs together hold at least $k$ such keys because their shards are disjoint. The global $k$-th score is therefore at least $v$. Every GPU computes the largest such $v$ over all choices of $m$ from the same gathered scores, which gives all GPUs an identical threshold without a coordinator. We call this the \emph{\sysname{} quorum threshold}. With $m=1$, the threshold reduces to the single-scalar bound, whereas $m=N$ keeps the threshold close to the global $k$-th score under round-robin sharding because each GPU then holds about $k/N$ of the top keys.

This paper presents Certified Key Indexing (\sysname), which first shrinks local scoring in a stage that we call \emph{local screening}. Under DCP, each GPU runs all indexer heads on every key in its shard, although only about $k/N$ of these keys can enter the global top $k$. Local screening runs all indexer heads only on the keys that may still enter the global top $k$. The difficulty is that finding these keys with the threshold requires a score for every key. Local screening resolves this circularity with an inexpensive scorer that is trained offline to approximate the indexer. Each GPU computes the \sysname{} quorum threshold over the resulting screening scores and runs all indexer heads only on the keys above the threshold. The expensive multi-head scoring thus follows the share of the global top $k$ on each GPU instead of the length of its shard.

\sysname\ then shrinks the candidate exchange in a stage that we call \emph{distributed selection}. Distributed selection consists of two algorithms: the tuning-free \sysname-Quorum and \sysname-Short, which is faster when top keys spread evenly. Under DCP, each GPU sends $k$ candidates, although only about $k/N$ of them can enter the global top $k$. After local screening, each GPU holds indexer scores for its remaining candidates. The \sysname{} quorum threshold over these scores is a provable lower bound on the global $k$-th score. \sysname-Quorum sends only the candidates above this threshold, which keeps the exchange on the order of $k$ candidates per query as the GPU count grows. When top keys spread evenly, an extra communication round costs more than the data it saves. \sysname-Short therefore skips the threshold round and instead makes an optimistic guess that every GPU later checks~\citep{hubschle2016topk}. Each GPU sends its few highest-scoring candidates at once and reports the highest score that it holds back. If every merged candidate outscores all held-back scores, the guess is certified to be exact. Otherwise, the GPUs fall back to the full candidate exchange. Because neither variant discards a candidate that can enter the global top $k$, distributed selection preserves the exact top $k$ among the screened candidates.

We implement \sysname\ in vLLM~\citep{kwon2023vllm} with fused Triton and CUDA kernels, totally in 6,350 lines of code. We evaluate \sysname\ with 744B \mbox{GLM-5.1}~\citep{glm2026glm5} and 671B \mbox{DeepSeek-V3.2}~\citep{deepseek2025v32} on NCSA DeltaAI and on Chameleon at TACC. Figure~\ref{fig:opener} shows that on \mbox{128 GH200 GPUs} of DeltaAI, \sysname\ selects keys $4.29\times$ faster than vLLM with $39.3\times$ less per-GPU traffic. \sysname\ also speeds up 671B vLLM 1M-token serving on 16 GH200 GPUs by $1.30\times$ per step ($1.26\times$ time to first token, or TTFT) over vLLM with the same sub-chunk sizing. On Chameleon, \sysname\ selects keys $1.90\times$ faster than the original \mbox{GLM-5.1} indexer for a 1M-token prompt. With \mbox{DeepSeek-V3.2}, \sysname\ matches the quality of DSA on 50 \mbox{PG-19}~\citep{rae2020pg19} books, 503 \mbox{LongBench v2}~\citep{bai2025longbench2} questions, and 1,300 RULER~\citep{hsieh2024ruler} prompts. 

In summary, this paper makes the following four contributions:

\begin{itemize}\setlength{\itemsep}{1pt}\setlength{\parskip}{0pt}\setlength{\topsep}{2pt}
  \item We identify why key selection stops scaling when the KV cache is sharded over many GPUs: the candidate exchange of vLLM grows linearly with the GPU count, whereas the single-scalar bound removes almost no candidates under round-robin sharding.
  \item We design \sysname, which derives the \sysname{} quorum threshold from a few scores on each GPU and applies the threshold to both local screening and distributed selection. We demonstrate that distributed selection never drops a key of the exact top $k$ among the screened candidates.
  \item We implement \sysname\ in vLLM with fused Triton and CUDA kernels for local screening, rescoring, and certified exchange on NVIDIA H100 and GH200 GPUs. The open-source implementation at \url{https://github.com/hpdic/certk_release} has 6,350 lines of code.
  \item We evaluate \sysname\ with two production LLMs (\mbox{GLM-5.1}, \mbox{DeepSeek-V3.2}) on Chameleon and on up to 128 GH200 GPUs of DeltaAI, where \sysname\ matches the quality of DSA while significantly reducing the latency and traffic.
\end{itemize}

\section{Background and Motivation}
\label{sec:background}

\subsection{Sparse-Attention Indexing under DCP}
\label{sec:bg-sharded}

The DSA indexer~\citep{deepseek2025v32} uses all of its heads to score every key available to a query.
For a query at position $t$ in a prompt of length $L$, the indexer takes the query's hidden state $\mathbf{h}_t$ as input.
The indexer has $H$ heads, numbered $j=1,\ldots,H$. Head $j$ produces a $d$-dimensional query vector $\mathbf{q}_{t,j}$ and a signed scalar weight $w_{t,j}$.
To score a key $\mathbf{k}_s$ at position $s \le t$, all heads use the same $d$-dimensional key vector.
Each head takes the dot product of its query vector with the key and applies $\mathrm{ReLU}(x)=\max(0,x)$. The weighted sum of the head outputs gives the score of key $s$ for query $t$
\begin{equation}
I_{t,s} = \sum_{j=1}^{H} w_{t,j}\,\mathrm{ReLU}\!\left(\mathbf{q}_{t,j}^{\top}\mathbf{k}_s\right).
\label{eq:dsa-score}
\end{equation}
In Eq.~\eqref{eq:dsa-score}, $\mathbf{k}_s = \lambda_s \widehat{\mathbf{k}}_s$, where $\widehat{\mathbf{k}}_s$ is the cached FP8 \texttt{e4m3} vector~\citep{micikevicius2022fp8} and $\lambda_s$ is its power-of-two scale.
Since the scale is positive, the indexer can apply it after ReLU.

The main attention then reads only the $k$ keys with the highest indexer scores. Recent long-context Mixture-of-Experts models combine this indexer with Multi-Head Latent Attention (MLA)~\citep{deepseek2024v2,deepseek2024v3}, which caches one latent key per token for all attention heads.
\mbox{DeepSeek-V3.2}~\citep{deepseek2025v32config} uses $H=64$, $d=128$, and $k=2048$ in all 61 layers. The 744B \mbox{GLM-5.1}~\citep{glm2026glm5} uses $H=32$ and $k=2048$ in 78 layers. \mbox{GLM-5.2}~\citep{zai2026glm52} and \mbox{DeepSeek-V4.1-Flash}~\citep{deepseek2026v41} use~the~same~\mbox{indexer}~design.

vLLM~\citep{kwon2023vllm} serves these models on many GPUs with tensor parallelism~\citep{narayanan2021megatron} for the weights and DCP for the KV cache. DCP shards the cache by token position over $N$ GPUs. Its default layout, \texttt{interleaved64}, assigns blocks of 64 consecutive tokens to the GPUs in round-robin order. Key $s$ therefore resides on GPU $\lfloor (s - 1)/64 \rfloor \bmod N$, which gives every GPU about $L/N$ keys at every prompt length. During prefill, vLLM processes the prompt in chunks of $Q$ query tokens~\citep{agrawal2024sarathi}. For each chunk, every GPU computes Eq.~\eqref{eq:dsa-score} for all of its keys with DeepGEMM~\citep{deepseek2025deepgemm} and selects its local top $k$ with radix selection~\citep{li2024radik}. Every GPU then sends $k$ candidates per query in one all-gather, each as a 4-byte score and a 4-byte key index. A CuteDSL merge kernel finally selects the global top $k$ from the $Nk$ gathered candidates and passes them to FlashMLA~\citep{deepseek2025flashmla}.

\subsection{Cost of Scoring and Exchange}
\label{sec:bg-cost}

On one GPU or within one NVLink node, local scoring dominates the cost of key selection. During prefill, DeepGEMM~\citep{deepseek2025deepgemm} writes a $Q \times (L/N)$ matrix of FP32 scores to GPU memory. vLLM~\citep{kwon2023vllm} and SGLang~\citep{zheng2024sglang} then read every row of this matrix twice for radix selection. For a chunk of $Q=4096$ queries over 128K keys on one GPU, the matrix occupies 2.0~GiB and saturates the memory bandwidth. When serving moves from prefill to decode, each step processes one query per request, which gives the indexer only 8,192 multiply-accumulate operations per 132 bytes read from the FP8 key cache. This arithmetic intensity falls below the ratio of peak compute throughput to memory bandwidth on Hopper GPUs~\citep{nvidia2022h100}, making key-cache reads the bottleneck for decode indexing.

Figure~\ref{fig:opener} reports key selection time and per-GPU traffic for our replay of one \mbox{DeepSeek-V3.2}~\citep{deepseek2025v32} layer on DeltaAI.
Each run uses a 1M-token context and a chunk of $Q=4096$ prefill queries.
In the baseline ring all-gather, each GPU sends $Qk$ score and index pairs in each of $N-1$ rounds. With 8 bytes per pair, this amounts to $8(N-1)Qk$ logical bytes sent per GPU and layer.
For $k=2048$, this traffic grows from 0.47 to 1.01~GB per GPU as we scale from two nodes (8 GPUs) to four (16 GPUs) in Figure~\ref{fig:opener}(b).
Over those same runs, the exchange grows from 41.1\% to 72.9\% of the measured key selection time, as Figure~\ref{fig:opener}(a) shows.

\subsection{Limitations of Existing Approaches}
\label{sec:bg-existing}

Table~\ref{tab:existing} shows that existing approaches shrink at most one of the two steps of key selection under DCP. Training-free selectors such as Quest~\citep{tang2024quest}, SnapKV~\citep{li2024snapkv}, and StreamingLLM~\citep{xiao2024streamingllm} use heuristics to select keys. Native Sparse Attention (NSA)~\citep{yuan2025nsa} and MoBA~\citep{lu2025moba} include block-level selection. Figure~\ref{fig:quality}(b,c) shows that in our 671B evaluation, the three training-free selectors and MoBA score below DSA on \mbox{LongBench v2} and RULER. Head pruning~\citep{michel2019sixteen} and single-GPU methods such as AttnEx~\citep{zhao2026attnex} and AttentionIndex~\citep{park2026attentionindex} reduce local scoring work. Each GPU still sends its local top $k$ in the candidate exchange. Distributed top-$k$ algorithms such as TPUT~\citep{cao2004tput} shrink the exchange with several rounds of host synchronization. These algorithms start from fully computed scores and leave local scoring unchanged.

\begin{table}[t]
\centering
\caption{Properties of existing approaches and of \sysname.}
\label{tab:existing}
\footnotesize
\setlength{\tabcolsep}{2.2pt}
\begin{tabular}{@{}lccccc@{}}
\toprule
Approach & Token & Exact & Shrinks & Shrinks & Fixed \\
 & level & top $k$ & scoring & exchange & shape \\
\midrule
Training-free selectors~\citep{tang2024quest,li2024snapkv,xiao2024streamingllm} & $\times$ & $\times$ & $\checkmark$ & $\times$ & $\checkmark$ \\
vLLM DCP~\citep{kwon2023vllm} & $\checkmark$ & $\checkmark$ & $\times$ & $\times$ & $\checkmark$ \\
TPUT~\citep{cao2004tput} (multi-round) & $\checkmark$ & $\checkmark$ & $\times$ & $\checkmark$ & $\times$ \\
AttnEx~\citep{zhao2026attnex} (single-node) & $\checkmark$ & $\times$ & $\checkmark$ & $\times$ & $\checkmark$ \\
\sysname-Short (moderate $N$) & $\checkmark$ & $\checkmark$ & $\checkmark$ & $\checkmark$ & $\checkmark$ \\
\sysname-Quorum (large $N$) & $\checkmark$ & $\checkmark$ & $\checkmark$ & $\checkmark$ & $\times$ \\
\bottomrule
\end{tabular}
\end{table}

\begin{figure}[t]
\centering
\includegraphics[width=\columnwidth]{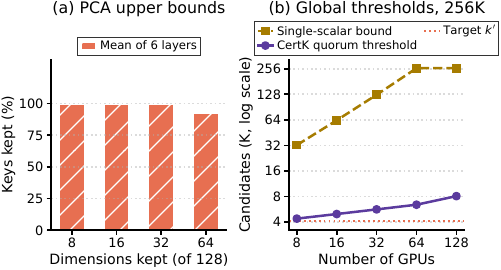}
\caption{Keys kept by PCA bounds and by global thresholds.}
\label{fig:barriers}
\end{figure}

Figure~\ref{fig:barriers}(a) shows that upper bounds based on principal component analysis (PCA) rule out few keys even with the exact top-2048 cutoff.
In six \mbox{DeepSeek-V3.2}~\citep{deepseek2025v32} layers (zero-based indices 10, 20, 30, 40, 50, and~60), projecting from 128 to 8, 16, or 32 dimensions rules out none of the 128K keys.
At 64 dimensions, the bound rules out only 7.7\% on average.
The global screening target $k'\ge k$ specifies how many candidates to retain for rescoring per query. With a target of 4096, the single-scalar bound initially retains about $k'$ candidates on each GPU.
Figure~\ref{fig:barriers}(b) shows the total growing nearly in proportion to the GPU count before leveling off between 64 and 128 GPUs near the full context size of 256K keys.
The candidate count grows much more slowly with the \sysname{} quorum threshold, which pools scores across shards.

These results motivate an inexpensive scorer that ranks keys before the full indexer runs.
A shared cutoff must keep the candidate set small even when DCP spreads the best keys across GPUs.
After rescoring, the exchange must send far fewer than $Nk$ pairs and still return the exact top $k$ among the screened candidates.

\begin{figure*}[t]
\centering
\includegraphics[width=\textwidth]{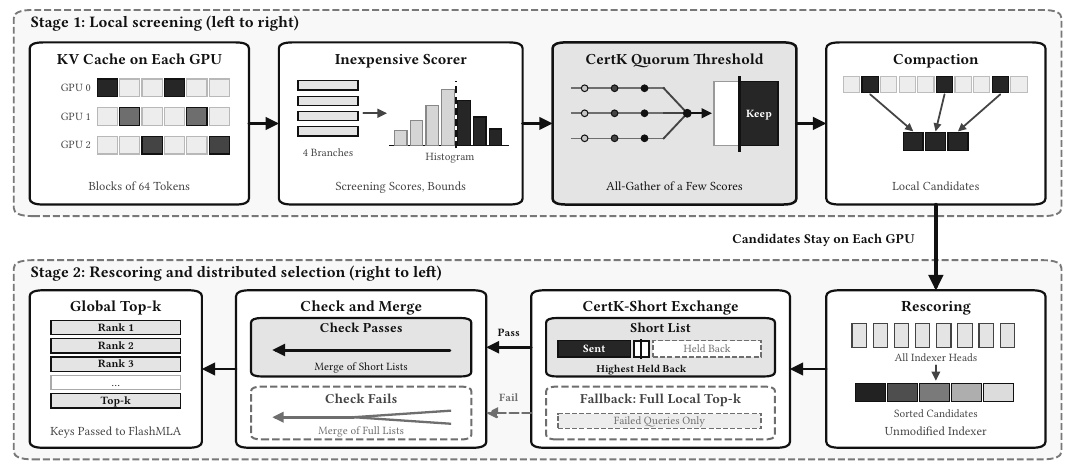}
\caption{Local screening and distributed selection in \sysname.}
\label{fig:arch}
\end{figure*}

\section{Design of CertK}
\label{sec:design}

Figure~\ref{fig:arch} shows how \sysname\ screens keys locally and exchanges candidates to recover the highest-scoring keys for attention. Each GPU applies the shared screening threshold to its inexpensive scores and runs the full indexer only on the keys that pass. To merge the rescored candidates, the GPUs use either a fixed-size exchange with a fallback check or an exchange sized by a second threshold on the full indexer scores. Table~\ref{tab:notation} defines the symbols used in the design and its cost analysis.

\begin{table*}[t]
\centering
\caption{Notation used in \sysname.}
\label{tab:notation}
\footnotesize
\setlength{\tabcolsep}{2.2pt}
\renewcommand{\arraystretch}{0.94}
\begin{tabular*}{\textwidth}{@{\extracolsep{\fill}}ll ll ll ll@{}}
\toprule
\multicolumn{2}{@{}l}{Workload and indexer}
& \multicolumn{2}{l}{Screening and quorum}
& \multicolumn{2}{l}{Selection and serving}
& \multicolumn{2}{l@{}}{Cost analysis}\\
\cmidrule(lr){1-2}\cmidrule(lr){3-4}\cmidrule(lr){5-6}\cmidrule(lr){7-8}
$L$ & Prompt length & $k$ & Final attention size & $p$ & Short-list length & $\bar{c}_r$ & Mean screened per GPU \\
$Q$ & Prefill chunk size & $k'$ & Screening target & $p^*$ & Min. fallback-free list length & $\bar{c}_2$ & Mean total passing $\tau_2$ \\
$B$ & Decode batch size & $r$ & Branch or GPU index & $\alpha$ & Oversampling factor & $B_{\mathrm{vLLM}}$ & vLLM traffic per GPU \\
$N$ & DCP GPU count & $R$ & Scorer branch count & $\alpha^*$ & Min. fallback-free factor & $B_{\mathrm{short}}$ & Short traffic per GPU \\
$W$ & Keys per GPU & $\mathbf{u}_{t,r}$ & Screening query vector & $u_t$ & Highest omitted score & $B_{\mathrm{quorum}}$ & Quorum traffic per GPU \\
$t$ & Query token position & $v_{t,r}$ & Screening branch weight & $\tau_t$ & Single-GPU prefill cutoff & $t_{\mathrm{lat}}$ & Collective startup time \\
$s$ & Key token position & $S_{t,s}$ & Screening score & $G$ & Prefill group width & $t_{\mathrm{sync}}$ & Count synchronization time \\
$H$ & Indexer head count & $m$ & Quorum size & $M$ & Prefill group count & $\beta_{\mathrm{net}}$ & Link bandwidth \\
$j$ & Indexer head index & $\mathcal{M}$ & Quorum size schedule & $G^\star$ & Modeled optimal group width & $\Delta T_{\mathrm{merge}}$ & Merge time saved \\
$d$ & Key dimension & $J$ & Number of quorum sizes & $n_{\mathrm{pool}}$ & Decode history depth & $c_{\mathrm{dsa}}$ & Indexer cost per pair \\
$\mathbf{h}_t$ & Query hidden state & $\underline{a}_r(m)$ & Local rank bound & $C_{\mathrm{pre}}$ & Mean prefill survivors & $c_R$ & Scorer cost per pair \\
$\mathbf{k}_s$ & Dequantized key & $t_m$ & Bound for quorum size $m$ & $H_{\mathrm{attn}}$ & Attention head count & $T_{\mathrm{loc}}^{\mathrm{vLLM}}$ & vLLM local scoring time \\
$\widehat{\mathbf{k}}_s$ & Cached FP8 key & $\tau_1$ & Cutoff on screening scores & $\mathrm{TP}$ & Tensor parallelism degree & $T_{\mathrm{loc}}^{\mathrm{certk}}$ & CertK local scoring time \\
$\lambda_s$ & FP8 key scale & $\tau_2$ & Cutoff on full indexer scores & $\mathrm{DCP}$ & DCP degree & $T_{\mathrm{fix}}$ & Fixed screening overhead \\
$\mathbf{q}_{t,j}$ & Indexer query vector & $v$ & Trial cutoff & $-\infty$ & Masked or missing score & $W^\star$ & Break-even shard size \\
$w_{t,j}$ & Indexer head weight & $\mathrm{TopKValue}_m$ & $m$-th largest value & $\#\{\cdot\}$ & Set size & & \\
$I_{t,s}$ & Full indexer score & $\mathrm{ReLU}$ & Rectified activation & $\mathbb{R}^d$ & Real $d$-dimensional space & & \\
\bottomrule
\end{tabular*}
\end{table*}

\subsection{Local Screening with an Inexpensive Scorer}
\label{sec:design-screen}

Local screening ranks the keys on each GPU with an inexpensive scorer that replaces the $H$ indexer heads with $R \ll H$ branches, numbered $r=1,\ldots,R$.
For query $t$, branch $r$ projects the hidden state $\mathbf{h}_t$ to a real $d$-dimensional query vector $\mathbf{u}_{t,r}\in\mathbb{R}^d$ and a signed scalar weight $v_{t,r}$.
The scorer reads the same cached FP8 key $\widehat{\mathbf{k}}_s$ and positive scale $\lambda_s$ as the full indexer. Factoring the scale out of ReLU gives the screening score $S_{t,s}$ for key $s$ and query $t$ as
\begin{equation}
S_{t,s} = \lambda_s \sum_{r=1}^{R} v_{t,r}\,\mathrm{ReLU}\!\left(\mathbf{u}_{t,r}^{\top}\widehat{\mathbf{k}}_s\right),
\label{eq:env-sign}
\end{equation}
where $\mathbf{u}_{t,r}^{\top}\widehat{\mathbf{k}}_s$ denotes the dot product between the query vector of branch $r$ and the cached FP8 key vector.

\sysname\ uses $R=4$ branches, which requires $16\times$ fewer multiply-accumulate operations than the 64 heads of \mbox{DeepSeek-V3.2}. To align these branches with the full indexer, we train only the scorer's query and weight projections offline on the frozen model by minimizing the Kullback--Leibler divergence between the softmax distributions of the full indexer scores (Eq.~\eqref{eq:dsa-score}) and the screening scores (Eq.~\eqref{eq:env-sign}) over all keys $s \le t$. Because this offline training updates only the query-side projections, both the model weights and the cached FP8 keys remain unchanged. Therefore, the scoring kernel reads the existing FP8 vectors $\widehat{\mathbf{k}}_s$ directly on Tensor Cores and applies $\lambda_s$ afterwards as an exact shift of the binary exponent. The kernel assigns $-\infty$ to masked future keys and skips dot products for blocks of consecutive keys that all satisfy $s>t$.

\subsection{\sysname{} Quorum Threshold}
\label{sec:design-quorum}

To retain the global top $k'$ under the screening scores, \sysname\ uses the quorum sizes $\mathcal{M}=\{1,2,4,\ldots,N\}$ and writes $J=\lceil\log_2 N\rceil+1$ for their count. For each size $m\in\mathcal{M}$, the GPU indexed by $r$ reports a lower bound $\underline{a}_r(m)$ on its $\lceil k'/m\rceil$-th highest screening score for keys at positions $s\le t$. If it has too few eligible keys, it reports $-\infty$. After the all-gather, each GPU uses $\mathrm{TopKValue}_m$ to select the $m$-th largest reported bound $t_m$ for size $m$. The screening threshold $\tau_1$ is the largest of these bounds:
\begin{equation}
t_m = \mathrm{TopKValue}_{m}\!\left(\{\underline{a}_r(m)\}_{r=0}^{N-1}\right), \qquad \tau_1 = \max_{m \in \mathcal{M}} t_m.
\label{eq:quorum}
\end{equation}
Every GPU thus obtains the same threshold.

Instead of sorting all local keys to obtain the $J$ lower bounds $\underline{a}_r(m)$, each GPU computes these bounds with a two-level radix histogram. Specifically, the histogram kernel maps each 32-bit floating-point score to an order-preserving 32-bit unsigned integer by flipping the sign bit for nonnegative scores and all bits for negative scores. For each target rank $\lceil k'/m \rceil$, a first pass histograms the leading bits to locate the coarse bin containing that rank, while a second pass histograms the next bit group inside those selected bins. Decoding each fine bin's lower edge gives a guaranteed lower bound $\underline{a}_r(m)$ on the local score at rank $\lceil k'/m \rceil$, because every key in or above that bin scores at least that lower edge and at least $\lceil k'/m \rceil$ local keys fall there.

For each finite $t_m$ in Eq.~\eqref{eq:quorum}, at least $m$ GPUs report a local lower bound of at least $t_m$. Each of those GPUs therefore holds at least $\lceil k'/m \rceil$ keys whose screening scores reach $t_m$.
Because the GPU shards are disjoint, these GPUs together hold at least $m\lceil k'/m \rceil \ge k'$ distinct keys with scores at least $t_m$.
Thus, each $t_m$ is a lower bound on the global $k'$-th highest screening score, as is the maximum $\tau_1$.
The global screened set consists of all keys with $s \le t$ and $S_{t,s} \ge \tau_1$ and therefore includes the global top $k'$ under the screening scores of Eq.~\eqref{eq:env-sign} along with all keys tied at the $k'$-th score.

When contiguous sharding puts the top $k'$ keys on one GPU, that GPU's local $k'$-th score equals the global cutoff. The $m=1$ term then gives a tight single-scalar bound up to histogram rounding. When 64-token round-robin sharding (\texttt{interleaved64}) spreads the top keys roughly evenly, the $m=N$ and $m=N/2$ terms pool high scores from many shards and can bring $\tau_1$ closer to the global cutoff. Pooling these high scores can reduce the candidate set from about $Nk'$ keys to about $k'$. Each GPU then uses a fused kernel to pack the indices with $S_{t,s}\ge \tau_1$ into a dense local candidate buffer.

\subsection{Distributed Selection}
\label{sec:design-exchange}

Each GPU prepares its local candidates for the exchange by rescoring them with the unmodified indexer. A sparse-gather Tensor Core kernel evaluates Eq.~\eqref{eq:dsa-score} only on those candidates in local memory. To match the vLLM merge order, the GPU packs each order-preserving 32-bit score above the bitwise-inverted 32-bit index and uses zero for empty slots. Sorting the packed integers in registers orders candidates by descending score and breaks ties by ascending key index.

Algorithm~\ref{alg:dist} gathers candidates either with fixed-size lists or with a cutoff derived from the rescored keys. Both rules begin with the same local screening and rescoring (\mbox{Lines~\ref{line:dist-screen}--\ref{line:dist-screen-end}}). The gathered candidates then enter a common merge that returns the top $k$ of the screened set (\mbox{Lines~\ref{line:dist-merge}--\ref{line:dist-merge-end}}).

With 64-token round-robin sharding, an even share of the screened top $k$ would give each GPU $k/N$ keys. The fixed-size exchange multiplies that share by an oversampling factor of at least one to allow for uneven placement. We round up to obtain the list length $p$, capped at $k$. We use a factor of two when the even share is at least 64 keys and otherwise tune it once per GPU count and prompt length. Each GPU sends its padded list and the highest score it leaves out, using $-\infty$ if all its candidates fit (\mbox{Lines~\ref{line:dist-fixed}--\ref{line:dist-short-gather}}).

A short list can leave out keys that belong in the global top $k$. To check the lists, each GPU takes the largest reported omitted score as the bound $u_t$ for each query (\mbox{Lines~\ref{line:dist-check}--\ref{line:dist-check-end}}). With padding excluded, the lists suffice when
\begin{equation}
\#\{\text{gathered keys scoring strictly above }u_t\} \ge k,
\label{eq:short-cert}
\end{equation}
because those $k$ keys outrank every omitted candidate.

\begin{algorithm}[t]
\caption{Certified distributed top-$k$ selection}
\label{alg:dist}
\begin{algorithmic}[1]
\REQUIRE Query chunk, local keys and scales, $k'$, $k$, exchange rule
\ENSURE Global top-$k$ indices of the screened set per query
\STATE \label{line:dist-screen} Score local keys and compute $J$ bounds per query
\STATE All-gather bounds and compute $\tau_1$ with Eq.~\eqref{eq:quorum}
\FORALL{queries $t$ in parallel}
    \STATE Keep local keys $s\le t$ with $S_{t,s}\ge\tau_1$
    \STATE Rescore and sort the retained keys
\ENDFOR \label{line:dist-screen-end}
\IF{using fixed-size lists of length $p$\label{line:dist-fixed}}
    \STATE \label{line:dist-short-gather} All-gather padded lists and their highest omitted scores
    \FORALL{queries $t$ in parallel\label{line:dist-check}}
        \STATE Set $u_t$ to the largest reported omitted score
        \IF{Eq.~\eqref{eq:short-cert} fails for $t$}
            \STATE Mark $t$ for fallback
        \ENDIF
    \ENDFOR \label{line:dist-check-end}
    \IF{any query is marked\label{line:dist-fallback}}
        \STATE All-gather local top $k$ for all marked queries
        \STATE Replace their short lists with the full lists
    \ENDIF \label{line:dist-fallback-end}
\ELSE \label{line:dist-threshold}
    \STATE Compute $J$ local rank scores per query with target $k$
    \STATE All-gather scores and set cutoff $\tau_2$ by Eq.~\eqref{eq:quorum}
    \STATE Exchange counts of candidates reaching $\tau_2$
    \STATE \label{line:dist-threshold-end} All-gatherv their scores and indices
\ENDIF
\FORALL{queries $t$ in parallel\label{line:dist-merge}}
    \STATE Merge the gathered candidates into the top $k$ for $t$
\ENDFOR \label{line:dist-merge-end}
\end{algorithmic}
\end{algorithm}

Because the check uses only the candidates and omitted-score bounds from the all-gather, every GPU identifies the same failed queries. If any query fails, the GPUs collect their full local top $k$ for all affected queries in one fallback all-gather (\mbox{Lines~\ref{line:dist-fallback}--\ref{line:dist-fallback-end}}). The full lists suffice because a key outside a local top $k$ already has $k$ keys ahead of it on its own GPU under the global tie order. We call this fixed-size exchange \sysname-Short, with the check and fallback adapted from \citet{hubschle2016topk}.

Local screening computes $\tau_1$ from the inexpensive scores with target $k'$. After rescoring, the threshold-based exchange applies the same quorum rule to full indexer scores with target $k$, giving the exchange threshold $\tau_2$. For any finite $\tau_2$, the local ranks of the contributing GPUs account for at least $k$ distinct rescored keys that reach the threshold. The GPUs therefore exchange counts and gather all candidates at or above $\tau_2$ in a variable-size all-gather (all-gatherv), preserving the screened top $k$ even with tied scores (\mbox{Lines~\ref{line:dist-threshold}--\ref{line:dist-threshold-end}}). We call this exchange \sysname-Quorum.

\paragraph{Time and Space Complexity.}
For $Q$ queries and $W=L/N$ keys per GPU, screening runs $R$ branches for $2QWRd$ FP8 multiply-accumulate operations. Histograms and compaction read the scores $O(1)$ times. Gathering $J$ bounds sends $4(N-1)QJ$ bytes per GPU. On GPU $r$, the mean number of keys that pass screening per query is $\bar{c}_r$, about $k'/N$ with tight bounds under \texttt{interleaved64}. Rescoring them with $H$ heads takes $2Q\bar{c}_rHd$ operations. The short-list exchange sends $8(N-1)Q(p+1)$ bytes per GPU. Its fallback sends another $8(N-1)k$ bytes per marked query and GPU. \sysname-Quorum sends $O(Q(k'+N\log N))$ bytes (Section~\ref{sec:design-analysis}). The sort and merge require $O(Qk\log k)$ work and $O(QW+QNp)$ extra memory on each participating GPU.

\subsection{Single-GPU Execution}
\label{sec:design-single}

On one GPU, \sysname\ screens and rescores the keys locally before passing the selected indices to attention. Prefill stores group maxima to avoid writing the score matrix, while decode uses recent selections to set its cutoff and half-width keys to reduce bytes read.

Algorithm~\ref{alg:single} shares the screening and rescoring stages of Algorithm~\ref{alg:dist} and selects the final keys locally. With group width $G$, the first prefill pass stores the maximum visible score per query in each of the $M=\lceil L/G\rceil$ groups (\mbox{Lines~\ref{line:single-prefill}--\ref{line:single-prefill-end}}). For prompts up to 128K tokens, we use the faster single-pass FP8 screening kernel. During decode, each request stores its screening top $k'$ from the last $n_{\mathrm{pool}}$ steps in a ring buffer to take advantage of overlap between successive selections. The GPU deduplicates those recent keys and scores the unique keys at half width (\mbox{Lines~\ref{line:single-decode}--\ref{line:single-decode-end}}).

\begin{algorithm}[t]
\caption{Single-GPU prefill and decode}
\label{alg:single}
\small
\begin{algorithmic}[1]
\REQUIRE Local cache, queries, $k'$, $k$, mode, decode history
\ENSURE Top-$k$ key indices and updated history in decode
\FORALL{queries in parallel}
    \IF{prefill\label{line:single-prefill}}
        \STATE \label{line:single-prefill-end} Store the maximum visible score per key group
    \ELSE \label{line:single-decode}
        \STATE \label{line:single-decode-end} Score unique keys from recent steps at half width
    \ENDIF
    \STATE \label{line:single-cutoff} Start with cutoff $-\infty$
    \IF{at least $k'$ scores are stored}
        \STATE Use a radix lower bound on their $k'$-th highest score
    \ENDIF \label{line:single-cutoff-end}
    \STATE \label{line:single-scan} Scan with the same scorer and pack keys meeting cutoff
    \STATE \label{line:single-keep} Select the screening top $k'$ from the packed keys
    \IF{decode\label{line:single-history}}
        \STATE Append those keys to the request history
    \ENDIF \label{line:single-history-end}
    \STATE \label{line:single-rescore} Rescore the selected keys and return their top $k$
\ENDFOR
\end{algorithmic}
\end{algorithm}

Because the stored scores come from distinct keys, their $k'$-th highest value bounds the screening cutoff from below. A radix lookup gives the cutoff, denoted by $\tau_t$ in prefill, with $-\infty$ used if too few scores exist (\mbox{Lines~\ref{line:single-cutoff}--\ref{line:single-cutoff-end}}). The scan then packs keys that reach the cutoff and extracts their screening top $k'$ (\mbox{Lines~\ref{line:single-scan}--\ref{line:single-keep}}). Prefill uses per-warp segments to avoid global atomics. Decode saves the new selection for the next step even when the previous selections overlap little (\mbox{Lines~\ref{line:single-history}--\ref{line:single-history-end}}). Both paths finish in Line~\ref{line:single-rescore} by rescoring the selected keys with the full indexer and returning their top $k$.

\paragraph{Time and Space Complexity.}
The two prefill passes run $4QLRd$ FP8 operations over $Q$ queries and $L$ keys. With $C_{\mathrm{pre}}$ denoting the mean number of keys per query that pass $\tau_t$, they use $O(Ld+QM+QC_{\mathrm{pre}})$ bytes of GPU memory. Rescoring $k'$ keys with $H$ heads adds $2 Q k' H d$ operations and $O(Q k' d)$ bytes. For a decode batch of $B$ requests, the kernel reads $O(B L d/2)$ scan bytes and $O(B k' d)$ rescoring bytes, using $O(B n_{\mathrm{pool}} k')$ ring-buffer bytes.

\subsection{Traffic and Latency Analysis}
\label{sec:design-analysis}

We first count the bytes that one GPU sends in one layer under vLLM, \sysname-Short, and \sysname-Quorum for a prefill chunk of $Q$ queries on $N$ GPUs. In each of the $N-1$ ring rounds, a vLLM GPU relays $Qk$ eight-byte score-and-index pairs, which gives $B_{\mathrm{vLLM}}=8(N-1)Qk$ bytes. The smallest fallback-free oversampling factor $\alpha^*$ gives \sysname-Short a per-GPU list of $p^*=\min(k,\lceil \alpha^*k/N\rceil)$ candidates. With $J = \lceil \log_2 N \rceil + 1$ 4-byte quorum bounds and one 8-byte highest omitted score per query, \sysname-Short sends
\begin{equation}
B_{\mathrm{short}} = (N - 1)\,Q\!\left(4 J + 8(p^* + 1)\right)
\label{eq:bytes-short}
\end{equation}
bytes. For \sysname-Quorum, $\bar{c}_2$ is the mean total number of candidates per query reaching $\tau_2$ across all GPUs. Each GPU sends its share of these candidates, $2J$ 4-byte bounds, and one 4-byte count per query, for a total of
\begin{equation}
B_{\mathrm{quorum}} = (N - 1)\,Q\!\left(4(2J + 1) + \frac{8\,\bar{c}_2}{N}\right).
\label{eq:bytes-quorum}
\end{equation}

We next compare how the three counts grow with $N$ for a fixed chunk. The vLLM count grows as $O(Nk)$ because every round relays a full $k$-entry list per query. In contrast, $p^*$ shrinks as $k/N$ until rounding or clustering dominates, which keeps the candidate payload of \sysname-Short at $O(k)$. However, because a 64-token block remains on one GPU as $N$ grows, top keys that cluster within such blocks can stop $p^*$ from shrinking, raising the short-list payload to $O(Np^*)$. The candidate payload of \sysname-Quorum instead stays near $8Q\bar{c}_2(N-1)/N=O(k')$, while the bounds and counts of \sysname-Quorum grow only as $O(N\log N)$. Comparing Eqs.~\eqref{eq:bytes-short} and~\eqref{eq:bytes-quorum} shows that \sysname-Quorum sends fewer bytes than \sysname-Short whenever $N p^* > \bar{c}_2 + \tfrac{1}{2} N(J - 1)$.

We then derive when the smaller transfers of \sysname-Quorum outweigh its extra collectives. We estimate communication time by dividing the bytes sent by the link bandwidth $\beta_{\mathrm{net}}$ and adding a fixed startup time $t_{\mathrm{lat}}$ for each collective. In addition, $\Delta T_{\mathrm{merge}}(Np^*,\bar{c}_2)$ denotes the time saved by merging $\bar{c}_2$ instead of $Np^*$ candidates. \sysname-Quorum is therefore faster than \sysname-Short only when the transfer and merge savings exceed the startup time of two extra collectives plus the count synchronization time $t_{\mathrm{sync}}$:
\begin{equation}
\frac{B_{\mathrm{short}} - B_{\mathrm{quorum}}}{\beta_{\mathrm{net}}} + \Delta T_{\mathrm{merge}}(N p^*, \bar{c}_2) > 2 t_{\mathrm{lat}} + t_{\mathrm{sync}}.
\label{eq:quorum-crossover}
\end{equation}

The query count $Q$ of an exchange decides how \sysname\ selects keys, because the savings in Eq.~\eqref{eq:quorum-crossover} grow with $Q$ while the startup costs do not. For long prefill chunks, \sysname-Quorum is faster when $Np^*$ far exceeds $\bar{c}_2$, as with clustered top keys, whereas \sysname-Short is faster otherwise. In contrast, multi-node decode processes only $Q=B$ queries for batch size $B$, which makes startup a large share of even one exchange. \sysname\ therefore runs distributed selection only in prefill and Algorithm~\ref{alg:single} on each GPU in decode.

We now turn to local scoring and find the shard size above which screening saves time. With $W$ keys per GPU, the full indexer costs $c_{\mathrm{dsa}}$ per query-key pair, giving the vLLM local scoring time $T_{\mathrm{loc}}^{\mathrm{vLLM}}(W)\approx c_{\mathrm{dsa}}QW$. Screening instead costs $c_R<c_{\mathrm{dsa}}$ per pair plus a fixed overhead $T_{\mathrm{fix}}(Q,k',k)$ per chunk for histograms, compaction, rescoring, and sorting, which gives
\begin{equation}
T_{\mathrm{loc}}^{\mathrm{certk}}(W) \approx c_R\,Q\,W + T_{\mathrm{fix}}(Q, k', k).
\label{eq:local-crossover}
\end{equation}
Equating the two local scoring times gives the break-even shard size $W^\star=T_{\mathrm{fix}}/((c_{\mathrm{dsa}}-c_R)Q)$ in keys per GPU. Below $W^\star$, any speedup must come from distributed selection, whereas above $W^\star$ screening also saves time.

A similar trade-off sets the prefill group width $G$ on a single GPU. A wider group writes fewer group maxima ($L/G$) in the first pass but raises the number of excess keys that pass $\tau_t$ in the second pass. If the excess grows in proportion to $Gk'$, balancing $Gk'$ against $L/G$ gives an optimal width $G^\star$ proportional to $\sqrt{L/k'}$. The kernel assigns neighboring groups to different per-warp segments to limit segment overflow. For independent bounded group loads, Hoeffding's inequality bounds the overflow probability~\citep{hoeffding1963probability}.

\section{System Implementation}
\label{sec:impl}

We implement \sysname\ in Python, Triton~\citep{tillet2019triton}, and CUDA for NVIDIA H100 and GH200 GPUs (\texttt{sm\_90a}) and integrate \sysname\ into vLLM~0.33.0~\citep{kwon2023vllm} by replacing only the functions on the key selection path at runtime. Before any timing run, we verify every custom kernel against unsharded FP32 and FP8 reference implementations, including tied scores and padded rows. The implementation has 6,350 lines of code, which we wrote with the assistance of Anthropic Claude and Google Gemini.

\subsection{GPU Kernels}
\label{sec:impl-kernels}

The inexpensive scorer runs as one fused kernel per GPU, loading each block of consecutive FP8 keys once into shared memory and accumulating all $R=4$ branches of Eq.~\eqref{eq:env-sign} on Hopper Tensor Cores with 64-bit row offsets to avoid overflow up to 1M keys. Single-GPU kernels (Section~\ref{sec:design-single}) use Hopper \texttt{wgmma} instructions for prefill and 64-dimensional decode keys, while all configurations share one Triton kernel to rescore survivors with all 64 FP8 indexer heads.

We fuse the operations around scoring into Triton kernels for histograms, compaction, and register sorting. First, the histogram kernel builds two-level radix histograms (12 leading bits then 10 bits over 2048-column blocks), caching rank tensors and multiprocessor counts to compute all $J = \lceil \log_2 N \rceil + 1$ fine histograms in one scan. Second, the compaction kernel filters scores against $\tau_1$ directly into dense rows without masks or prefix sums. Third, a register-sorting kernel orders the 64-bit keys of Section~\ref{sec:design-exchange} (variants up to 2048 and 4096 columns) to match vLLM's merge order bit for bit.

\subsection{Integration with vLLM}
\label{sec:impl-vllm}

Our replacement functions target the \texttt{FLASHMLA\_SPARSE} backend with \texttt{interleaved64} sharding and \texttt{fp8\_ds\_mla} caches. These functions wrap the indexer, local top-$k$, candidate all-gather, and global merge inside \texttt{DeepseekV32Attention} while leaving FlashMLA~\citep{deepseek2025flashmla} and Mixture-of-Experts weights unmodified, with a CUDA-event profiler splitting key selection into six parts. To avoid extra NVIDIA Collective Communications Library (NCCL) buffers at 96\% GPU memory utilization, the quorum all-gather reuses vLLM's existing DCP \texttt{pynccl} communicator rather than creating a second process group. On GH200 \texttt{aarch64} hosts, building DeepGEMM~\citep{deepseek2025deepgemm} guards a Blackwell-only intrinsic (\texttt{\_\_fmul2\_rn}) and links \texttt{elfutils}, while multi-node runs pin Gloo and NCCL to \texttt{hsn0} and disable symmetric-memory all-reduce to avoid deadlocks.

For \mbox{DeepSeek-V3.2}~\citep{deepseek2025v32}, $H_{\mathrm{attn}}=128$ counts attention heads. With tensor and decode context parallelism degrees $\mathrm{TP}$ and $\mathrm{DCP}$, the sparse FlashMLA backend enforces $(H_{\mathrm{attn}}/\mathrm{TP})\cdot\mathrm{DCP}\le64$. Because the model holds 643~GB of FP8 weights (80.4~GiB per GPU across eight 95.1~GB GH200 GPUs), two nodes support at most $\mathrm{TP}=8$ and $\mathrm{DCP}=4$, whereas reaching $\mathrm{DCP}=8$ requires $\mathrm{TP}=16$ across four nodes. We therefore run full-model vLLM serving at $N \in \{4, 8\}$ and measure standalone key selection for $N \in \{2, 4, 8\}$ on up to two nodes and for $N \in \{16, 32, 64, 128\}$ on up to 32 nodes.

In vLLM~0.33.0, prefill sub-chunks are sized from the full prompt length $L$ even though each GPU holds only $L/\mathrm{DCP}$ keys, which multiplies the collective launches in each step. \sysname\ instead sizes sub-chunks from $4\lceil L/\mathrm{DCP}\rceil$ keys. At high GPU memory utilization, the host-side \texttt{all\_gather\_object} calls of vLLM also fragment the GPU memory allocator. \sysname\ therefore replaces these calls with reductions over fixed 64-byte device tensors, which keep memory stable across ranks. \sysname\ also fuses candidate packing and certification into Triton kernels to shorten the merge.

\subsection{Inexpensive Scorer Training}
\label{sec:impl-distill}

To train the inexpensive scorer against the frozen indexer, a layer-streamed harness passes disjoint 128K-token \mbox{PG-19}~\citep{rae2020pg19} calibration documents through one frozen layer at a time, recording query states, hidden states, and full indexer scores. The harness then uses those recorded targets to fit the four branch query projections and signed weights of Eq.~\eqref{eq:env-sign} for that layer with AdamW~\citep{loshchilov2019adamw} under the Kullback--Leibler divergence loss of Section~\ref{sec:design-screen}. For single-GPU decode, the same harness fits the half-width 64-dimensional key projection of Section~\ref{sec:design-single} by combining rotary dimensions at strided frequencies with unrotated dimensions.

The scorer stores its learned BF16 projections separately from the KV cache. With $R=4$ branches, the projections total 49.7M parameters (99.6~MB, 0.0074\% of total weights) across the 61 layers of \mbox{DeepSeek-V3.2}~\citep{deepseek2025v32}, and 83.7M parameters (167.6~MB, 0.011\% of total weights) across the 78 layers of \mbox{GLM-5.1}~\citep{glm2026glm5}. The layers train independently and therefore in parallel on separate GPUs.

\section{Evaluation}
\label{sec:eval}

\subsection{Experimental Setup}
\label{sec:eval-setup}

\paragraph{Baselines.}
Table~\ref{tab:baselines} lists the single-GPU baselines, which compare selector quality, and the distributed baselines, which separate the effects of local screening and candidate exchange. The single-GPU baselines are the deployed DSA indexer with all of its heads, DSA with half of its heads (32 for \mbox{DeepSeek-V3.2} and 16 for \mbox{GLM-5.1}), the inexpensive scorer alone without rescoring, and four sparse-attention selectors that run from their official code. Before the 671B runs, we reproduced a published result of each selector, for example the TriviaQA score of SnapKV on \mbox{LongBench}~\citep{bai2024longbench} (80.29 against the published 81.40). Among the distributed baselines, vLLM DCP is the reference and gathers the full local top $k$ of every GPU. \mbox{DSA-Short} and \mbox{DSA-Quorum} run the exchanges of \sysname-Short and \sysname-Quorum on full 64-head scores without local screening. \sysname-Scalar runs \sysname-Quorum with the single-scalar bound in place of the \sysname{} quorum threshold.

\paragraph{Datasets.}
The evaluation uses three long-context benchmarks for model quality and replayed \mbox{PG-19} inputs for the system measurements. The quality benchmarks run the full 671B model on 50 held-out \mbox{PG-19}~\citep{rae2020pg19} books at 32K and 128K tokens, on all 503 multiple-choice questions of \mbox{LongBench v2}~\citep{bai2025longbench2}, and on all 13 tasks of RULER~\citep{hsieh2024ruler} at 32K tokens with 100 prompts per task. To keep the full 61-layer runs deterministic and affordable, we score each \mbox{LongBench v2} question by the log-likelihood of its answer options and each RULER prompt by whether the model predicts the exact answer tokens under teacher forcing. Teacher forcing compares all selectors on identical prompts, although its absolute RULER accuracy (70.47\% for DSA) differs from the accuracy of open-ended generation. The system measurements replay chunks of 4096 prefill queries and the decode inputs of seven layers, which we captured from \mbox{DeepSeek-V3.2} on held-out \mbox{PG-19} books. Prompts longer than 128K tokens concatenate the layer-3 keys of up to eight different 128K-token books, so that no cached key repeats up to 1M tokens.

\paragraph{Models and Platforms.}
We evaluate \sysname\ with the production-scale 671B \mbox{DeepSeek-V3.2} and 744B \mbox{GLM-5.1} models on two multi-GPU platforms with up to 128 NVIDIA GH200 GPUs. NCSA DeltaAI provides the GH200 GPUs for the system measurements, whereas Chameleon at TACC provides H100 GPUs for the quality benchmarks and kernel measurements. \mbox{DeepSeek-V3.2} is the primary model for both quality and performance. \mbox{GLM-5.1} additionally tests how well the inexpensive scorer approximates a 32-head indexer. The 128 GH200 GPUs of our largest runs span 32 DeltaAI nodes. Each node holds four of these GPUs with 95.1~GB of usable high-bandwidth memory (HBM3e) each, 288 Grace \texttt{aarch64} cores, NVLink within the node, and four HPE Slingshot network interfaces. The DeltaAI nodes run PyTorch~2.14.0~\citep{paszke2019pytorch}, Triton~3.8.0~\citep{tillet2019triton}, DeepGEMM~2.9.4~\citep{deepseek2025deepgemm}, NCCL~2.30.7, and vLLM~0.33.0~\citep{kwon2023vllm}. Our Chameleon node has four NVIDIA H100 SXM GPUs with 96~GB of memory each and runs CUDA~12.6 and PyTorch~2.14; the quality benchmarks stream the 671B model layer by layer across these four GPUs, partitioning the books and questions evenly. Every timing run synchronizes all GPUs with CUDA events after warmup and reports the median over timed iterations of the maximum latency on any GPU.

\begin{table}[t]
\centering
\caption{Baselines for quality and for key selection.}
\label{tab:baselines}
\footnotesize
\setlength{\tabcolsep}{3pt}
\begin{tabular*}{\columnwidth}{@{\extracolsep{\fill}}lll@{}}
\toprule
Baseline & Local scoring & Candidate exchange \\
\midrule
\multicolumn{3}{@{}l}{\emph{Quality and single-GPU baselines}} \\
Deployed DSA~\citep{deepseek2025v32,glm2026glm5} & 64 or 32 FP8 heads & All $N k$ candidates \\
DSA with half of its heads & 32 or 16 FP8 heads & None \\
Inexpensive scorer alone & Inexpensive scorer & None \\
Quest~\citep{tang2024quest} & Page key bounds & None \\
MoBA~\citep{lu2025moba} & Mean key of each block & None \\
SnapKV~\citep{li2024snapkv} & Recent query votes & None \\
StreamingLLM~\citep{xiao2024streamingllm} & First and recent keys & None \\
\midrule
\multicolumn{3}{@{}l}{\emph{Distributed baselines and ablations}} \\
\mbox{DSA-Quorum} & All 64 FP8 heads & Quorum \\
\mbox{DSA-Short} & All 64 FP8 heads & Short with check \\
\sysname-Scalar & Scalar screening, rescoring & Quorum \\
\sysname-Quorum & Screening, rescoring & Quorum \\
\sysname-Short & Screening, rescoring & Short with check \\
\bottomrule
\end{tabular*}
\end{table}

\paragraph{Metrics.}
We measure model quality and the cost of key selection. The quality metrics are the mean negative log-likelihood (NLL) per token computed with the natural logarithm, task accuracy, and the recall of the DSA top $k$, which is the share of the keys selected by DSA that a selector also selects. Every difference in quality carries a 95\% paired bootstrap confidence interval with 10,000 resamples. For individual layers, we measure local scoring and exchange latency as well as application bytes sent per GPU. We count fallback queries and mismatches against the exact top $k$ of the global screened set. For full-model serving, we also measure prefill step latency and time to first token (TTFT).

\subsection{Long-Context Model Quality}
\label{sec:eval-quality}

We test whether local screening preserves the quality of DSA, because screening is the only stage of \sysname\ that can drop a key that DSA selects. We run all 61 layers of the 671B \mbox{DeepSeek-V3.2} with \sysname\ and with each quality baseline of Table~\ref{tab:baselines} on \mbox{PG-19}, \mbox{LongBench v2}, and RULER. To test whether the scorer also approximates an indexer with 32 heads, we measure the recall of the DSA top $k$ for each selector on seven layers of the 744B \mbox{GLM-5.1} at 128K tokens. In both models, \sysname\ screens with $R=4$ branches and a screening target of $k'=2k$, where attention reads $k=2048$ keys. To find which parts of screening preserve quality, the ablations select keys with the inexpensive scorer alone, which skips rescoring, or raise the target to $k'=4k$ with either four branches or one.

\begin{figure}[t]
\centering
\includegraphics[width=\columnwidth]{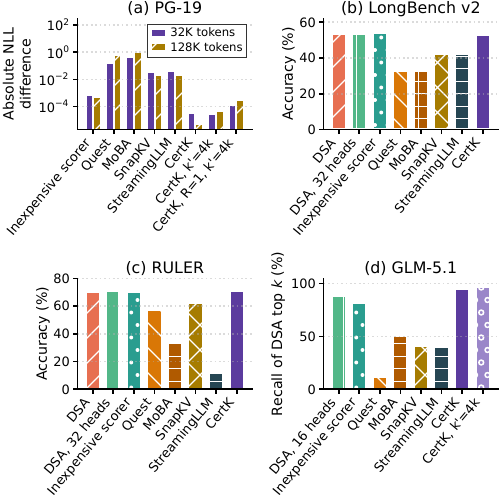}
\caption{Quality of \mbox{DeepSeek-V3.2} and \mbox{GLM-5.1}.}
\label{fig:quality}
\end{figure}

Figure~\ref{fig:quality} shows that local screening keeps the quality of DSA only with both rescoring and four scorer branches. On the 671B model, the 95\% confidence interval of every difference between \sysname\ and DSA in Figure~\ref{fig:quality}(a--c) includes zero. For example, \sysname\ answers 52.88\% of the \mbox{LongBench v2} questions correctly, against 53.28\% for DSA. In contrast, the inexpensive scorer alone and the four sparse-attention selectors, which skip the indexer, raise the \mbox{PG-19} NLL in Figure~\ref{fig:quality}(a) by margins whose confidence intervals exclude zero. Rescoring helps because the scorer then only has to keep each key of the DSA top $k$ among its top $k'$ candidates. Figure~\ref{fig:quality}(d) shows that without rescoring, the scorer recalls only 81.36\% of the DSA top $k$ on \mbox{GLM-5.1}, whereas \sysname\ recalls 95.16\% and outperforms DSA with half of its heads. With one branch, \sysname\ still raises the \mbox{PG-19} NLL at 128K tokens by such a margin in Figure~\ref{fig:quality}(a) even with $k'=4k$, whereas four branches need only $k'=2k$.

\subsection{Screening Speedup Without Exchange}
\label{sec:eval-single}

We first measure the speedup of screening by itself, because a single GPU runs no exchange and therefore isolates the time saved by local screening in prefill and by reusing recent selections at half key width in decode. The measurements run on one GH200 and one H100 with prompts from 32K to 1M tokens, comparing \sysname\ against the DSA indexer followed by radix selection or by the top-$k$ operator of PyTorch. In prefill, we time key selection alone and the whole \mbox{DeepSeek-V3.2} attention layer with FlashMLA, then repeat key selection with the 32-head indexer of \mbox{GLM-5.1}. In decode, we time key selection with $B=64$ requests and the whole decode layer with $B=1$, 16, and 64 requests. At 128K tokens, we also vary the decode history depth (recent steps used to set the cutoff) and the prefill group width, which trades group-maximum writes against packing passing keys (Section~\ref{sec:design-analysis}).

\begin{figure}[t]
\centering
\includegraphics[width=\columnwidth]{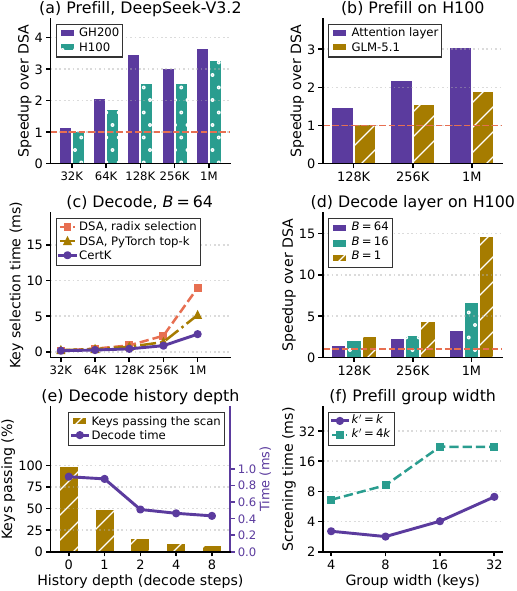}
\caption{Key selection on a single GPU.}
\label{fig:singlegpu}
\end{figure}

Figure~\ref{fig:singlegpu} demonstrates that screening speeds up key selection more as the prompt grows, because DSA runs the full indexer on every cached key whereas \sysname\ runs the full indexer only on the $k'$ rescored keys. In prefill, Figure~\ref{fig:singlegpu}(a) reports a $3.69\times$ speedup over DSA on GH200 at 1M tokens. Figure~\ref{fig:singlegpu}(b) confirms that this gain applies to the whole attention layer on H100 and to the 32-head indexer of \mbox{GLM-5.1} ($1.90\times$ at 1M tokens). In decode, Figure~\ref{fig:singlegpu}(c,d) measures up to $3.60\times$ faster key selection for $B=64$ requests than DSA with radix selection and faster whole-layer decode at every batch size. Figure~\ref{fig:singlegpu}(e) tracks decode history depth at 128K tokens, where eight recent decode steps halve selection time by leaving fewer than a tenth of keys passing the scan. Figure~\ref{fig:singlegpu}(f) illustrates why prefill uses a narrow group width: with $k'=k$, width~8 is fastest while wider groups loosen the cutoff and slow screening, whereas with $k'=4k$, width~4 is fastest and widths of 16 and 32 prune little.

\subsection{Contributions of Screening and Exchange}
\label{sec:eval-multinode}

We separate the contributions of local screening and the candidate exchange to the speedup of \sysname, because their relative cost changes when candidates cross the network between nodes. We therefore measure key selection on one DeltaAI node (four GH200 GPUs over NVLink) and on two nodes (eight GH200 GPUs over the inter-node network). Each run replays the key selection of one layer for 4096 prefill queries of \mbox{DeepSeek-V3.2} with vLLM and the five distributed variants of Table~\ref{tab:baselines} and checks every query against the exact top $k$ of the screened candidates. Prompts have 128K tokens by default and grow to 1M tokens on two nodes.

\begin{figure}[t]
\centering
\includegraphics[width=\columnwidth]{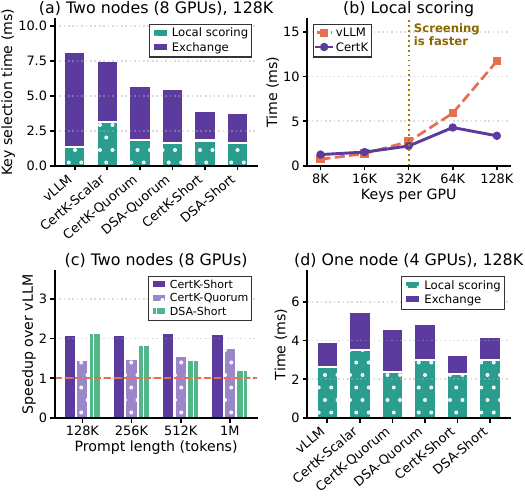}
\caption{Key selection on one and two 4-GH200 nodes.}
\label{fig:multinode}
\end{figure}

Figure~\ref{fig:multinode} separates the gains of the short exchange between nodes from those of local screening as shards grow and within one node. Figure~\ref{fig:multinode}(a) breaks down two-node selection at 128K tokens, where inter-node exchange takes 83.2\% of vLLM time; both \sysname-Short and \mbox{DSA-Short} cut this cost and select keys about twice as fast. Figure~\ref{fig:multinode}(b) compares local screening against all-head scoring and locates the crossover at about 32K keys per GPU. Figure~\ref{fig:multinode}(c) tracks two-node scaling past this shard size, where \sysname-Short stays above $2\times$ and \sysname-Quorum climbs to $1.76\times$, whereas exchange-only \mbox{DSA-Short} falls to $1.20\times$ at 1M tokens. Figure~\ref{fig:multinode}(d) contrasts this with one node at 128K tokens, where NVLink keeps exchange to 32.2\% of vLLM time and local scoring takes 67.8\%; combining screening and the short exchange makes \sysname-Short the only variant faster than vLLM ($1.21\times$). No run here or in Section~\ref{sec:eval-4node} mismatches the exact top $k$.

\subsection{Full-Model Serving in vLLM}
\label{sec:eval-2node}

We test whether faster key selection shortens the prefill step and TTFT when serving the full 61-layer, 671B \mbox{DeepSeek-V3.2} in vLLM with FP8 KV caches on two and four DeltaAI nodes. Two nodes ($\mathrm{TP}=8$, $\mathrm{DCP}=4$, 547K KV capacity) keep the candidate gather within each node and serve prompts up to 512K tokens in 4096-token chunks. Four nodes ($\mathrm{TP}=16$, $\mathrm{DCP}=8$, 4.97M KV capacity) exchange candidates between nodes and serve prompts up to 1M tokens in 8192-token chunks with NCCL \texttt{Simple}. On four nodes, vLLM and \mbox{DSA-Short} use the same sub-chunk sizing as \sysname-Short (Section~\ref{sec:impl-vllm}), which alone shortens vLLM TTFT at 1M tokens by 12\%. On two nodes, both baselines keep the default sizing because the sub-chunk sizing exhausts their memory from 256K tokens on.

\begin{figure}[t]
\centering
\includegraphics[width=\columnwidth]{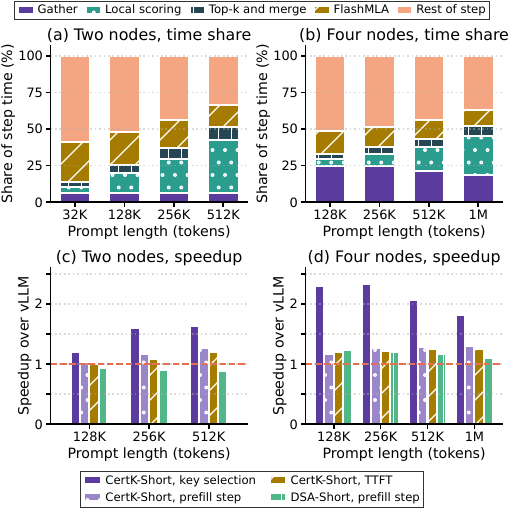}
\caption{Serving \mbox{DeepSeek-V3.2} in vLLM.}
\label{fig:serving2n}
\end{figure}

Figure~\ref{fig:serving2n} demonstrates how key selection (the bottom three segments: gather, local scoring, and top-$k$ and merge) exceeds half of prefill step time at long contexts, translating selection speedups into full-model step time and TTFT. Figure~\ref{fig:serving2n}(a) breaks down two-node serving over NVLink, where local scoring dominates key selection. Figure~\ref{fig:serving2n}(b) profiles four-node serving, where cross-node gather dominates at shorter prompts before local scoring catches up toward 1M tokens. Because this bottleneck shifts with node count and prompt length, live serving needs both screening and the short exchange. Figure~\ref{fig:serving2n}(c) reports two-node speedups, where exchange-only \mbox{DSA-Short} slows every step while \sysname-Short speeds up the step and TTFT up to 512K tokens. Figure~\ref{fig:serving2n}(d) compares four-node speedups, where \mbox{DSA-Short} fades as prompts grow while \sysname-Short cuts both costs to reach $1.82\times$ selection, $1.30\times$ step, and $1.26\times$ TTFT at 1M tokens.

\subsection{Scaling to 128 GH200 GPUs}
\label{sec:eval-4node}

We scale key selection to 128 GPUs to test which exchange keeps \sysname\ faster than vLLM as the per-GPU traffic of vLLM grows with the number of GPUs. Because the sparse backend in vLLM~0.33.0 limits live \mbox{DeepSeek-V3.2} serving to eight DCP GPUs in our setup (Section~\ref{sec:impl-vllm}), we replay the key selection of one layer on 16 to 128 GPUs, which span up to 32 of DeltaAI's 152 GH200 nodes (21\% of the cluster), with prompts up to 1M tokens. All runs use the \texttt{Simple} protocol of NCCL, because \texttt{LL128} stalls small all-gathers on 64 GPUs by up to $29.3\times$, whereas \texttt{Simple} changes the time of vLLM by less than 2\%. Besides the speedup and the per-GPU traffic, we sweep the oversampling factor $\alpha$ of \sysname-Short, the quorum sizes of \sysname-Quorum, and the round-robin block size.

\begin{figure}[t]
\centering
\includegraphics[width=\columnwidth]{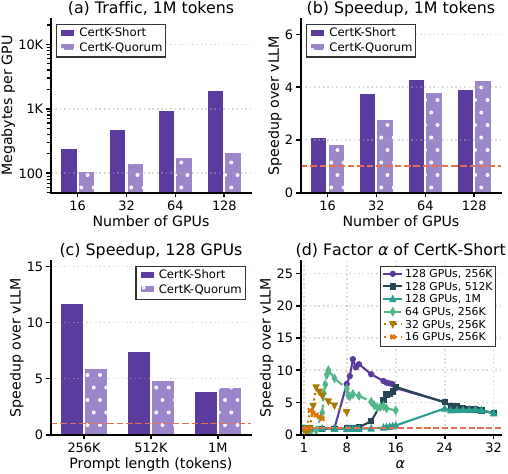}
\caption{Distributed selection on 16 to 128 GH200 GPUs.}
\label{fig:serving4n}
\end{figure}

Figure~\ref{fig:serving4n} compares how \sysname-Quorum scales to 128 GPUs without tuning against \sysname-Short, whose oversampling factor grows with scale. At 1M tokens, Figure~\ref{fig:serving4n}(a) plots per-GPU traffic, where \sysname-Short doubles with GPU count because each GPU's short list stops shrinking, while \sysname-Quorum stays near 200~MB per GPU, $39.3\times$ below vLLM in Figure~\ref{fig:opener}(b). Consequently, Figure~\ref{fig:serving4n}(b) confirms that \sysname-Quorum selects keys $4.29\times$ faster than vLLM on 128 GPUs and outpaces \sysname-Short, matching Eq.~\eqref{eq:quorum-crossover}. Figure~\ref{fig:serving4n}(c) reports 128-GPU speedups from 256K to 1M tokens, where \sysname-Short stays faster on shorter prompts and reaches $11.72\times$ at 256K tokens. However, Figure~\ref{fig:serving4n}(d) sweeps $\alpha$ for \sysname-Short: too small an $\alpha$ triggers fallback near or below $1\times$, too large an $\alpha$ adds traffic, and the peak shifts from $\alpha=2$ at 16 GPUs to $\alpha=24$ at 128 GPUs and 1M tokens, so no single $\alpha$ fits every scale.

\begin{figure}[t]
\centering
\includegraphics[width=\columnwidth]{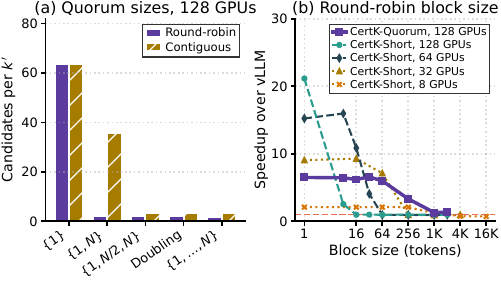}
\caption{Quorum sizes and round-robin block sizes.}
\label{fig:layouts}
\end{figure}

Figure~\ref{fig:layouts} evaluates how quorum sizes and sharding block sizes affect candidate counts and speedup. Figure~\ref{fig:layouts}(a) compares five quorum-size sets on 128 GPUs at 256K tokens, normalized by the screening target $k'=4096$: the single-scalar set $\{1\}$ keeps about $63.5\times$ as many candidates under both layouts, $\{1,N\}$ trims round-robin to $2.0\times$ while leaving contiguous at $35.7\times$, and adding intermediate sizes in $\{1,N/2,N\}$ or the doubling set reduces both layouts to $2$--$3\times$, matching the full $\{1,\ldots,N\}$ set. Figure~\ref{fig:layouts}(b) plots speedup against the round-robin block size (128K or 256K tokens) and confirms that \sysname-Quorum degrades far more slowly than \sysname-Short as blocks widen. Every \sysname-Short curve drops to $1\times$, and this drop occurs at smaller blocks with more GPUs (from 4K tokens on 8 GPUs down to 16 tokens on 128 GPUs). In contrast, \sysname-Quorum on 128 GPUs stays near $6\times$ through 64-token blocks and remains faster than vLLM up to 2K-token blocks.

\section{Related Work}
\label{sec:related}

\paragraph{Trainable Sparse Attention and Indexers.}
Early sparse transformers restricted which keys a query could read using fixed or clustered patterns~\citep{vaswani2017attention,child2019sparse,beltagy2020longformer,zaheer2020bigbird,kitaev2020reformer,roy2021routing} and external memories~\citep{wu2022memorizing,mohtashami2023landmark,bertsch2023unlimiformer}, whereas trainable models adopt block-level NSA~\citep{yuan2025nsa} and MoBA~\citep{lu2025moba} or token-level multi-head indexers over MLA~\citep{deepseek2024v2,deepseek2025v32,glm2026glm5,zai2026glm52,deepseek2026v41,kimi2025k2,yang2025qwen3}. Training-free alternatives include H2O~\citep{zhang2023h2o}, StreamingLLM~\citep{xiao2024streamingllm}, SnapKV~\citep{li2024snapkv}, PyramidKV~\citep{cai2024pyramidkv}, DuoAttention~\citep{xiao2025duoattention}, InfLLM~\citep{xiao2024infllm}, Quest~\citep{tang2024quest}, SparQ~\citep{ribar2024sparq}, MInference~\citep{jiang2024minference}, and RetrievalAttention~\citep{liu2024retrievalattention}, which choose keys or reduce cache reads using eviction, retrieval, or scoring heuristics. On the 671B model, the alternatives tested in Section~\ref{sec:eval-quality} score below DSA on the reported accuracy benchmarks. KV quantization~\citep{liu2024kivi,hooper2024kvquant} and head pruning~\citep{michel2019sixteen,voita2019analyzing} still read every key or score every key with all remaining heads, while AttnEx~\citep{zhao2026attnex} reallocates heads and AttentionIndex~\citep{park2026attentionindex} builds inverted files on one node. \sysname\ screens each shard before running the original indexer and reduces the number of candidates that GPUs exchange.

\paragraph{Distributed Top-$k$ Selection.}
TPUT~\citep{cao2004tput} prunes candidates from the network exchange using three host-synchronized rounds. For randomly partitioned inputs, \citet{hubschle2016topk} adopt the largest local threshold and retry with more candidates if fewer than $k$ exceed that threshold. \sysname-Short adapts that check to a fixed-shape GPU collective. Ok-Topk~\citep{li2022oktopk} predicts gradient thresholds from prior iterations without guaranteeing exact top $k$, whereas Dr.~Top-k~\citep{gaihre2021drtopk} bounds single-GPU top $k$ via subrange maxima but disables multi-GPU threshold exchange due to synchronization cost. Sensor-network quantile summaries~\citep{greenwald2004sensor} bound global order statistics from local ranks, while inner-product indexes~\citep{johnson2019faiss,guo2020scann,malkov2020hnsw,shrivastava2014alsh} and branch-and-bound pruning~\citep{ram2012mips,teflioudi2015lemp} target static single-vector queries at small $k$. \sysname\ instead derives a certified global $k$-th score lower bound from $\log_2 N + 1$ local scores per GPU in one all-gather.

\paragraph{Context Parallelism.}
Prior systems distribute long-context attention, model state, or request work over GPUs~\citep{liu2024ringattention,narayanan2021megatron,agrawal2024sarathi,kwon2023vllm,zheng2024sglang}. The DCP merge of vLLM for Kimi K3.1 Pro~\citep{vllm2026kimi} sends a fixed candidate quota per GPU and resends the full local top $k$ on overflow, resembling \sysname-Short with a fixed quota, whereas LongCat Sparse Attention~\citep{zan2026longcat} and LongStraw~\citep{zhou2026longstraw} gather every GPU's full local top $k$. \sysname\ applies local screening before the exchange and returns the exact top $k$ of the screened candidates.

\paragraph{GPU Top-$k$ Kernels and Attention Primitives.}
IO-aware kernels such as FlashAttention~\citep{dao2022flashattention,dao2024flashattention2,shah2024flashattention3}, FlexAttention~\citep{dong2024flexattention}, FlashInfer~\citep{ye2025flashinfer}, and FlashMLA~\citep{deepseek2025flashmla} keep main attention on chip, whereas GPU radix and histogram selectors~\citep{satish2009gpusort,merrill2011radix,zhang2023airtopk,li2024radik} still scan dense DeepGEMM~\citep{deepseek2025deepgemm} scores in GPU memory. \sysname\ runs screening and full-head rescoring on Hopper Tensor Cores and uses radix bounds and register sorting for candidate selection.

\section{Conclusion}
\label{sec:conclusion}

This work addresses local scoring and candidate-exchange bottlenecks in sparse-attention indexing under Decode Context Parallelism. We present \sysname, built on a certified quorum threshold from $\log_2 N + 1$ scores per GPU. \sysname\ pairs local screening with exact distributed selection (\sysname-Short and tuning-free \sysname-Quorum), cutting full-head scoring and linear traffic with exact top~$k$ over screened candidates. Evaluation on 671B \mbox{DeepSeek-V3.2} and 744B \mbox{GLM-5.1} matches DSA quality and speeds up single-GPU selection up to $3.69\times$ (prefill) and $3.60\times$ (decode). In 1M-token 671B vLLM serving on 16 GH200 GPUs, \sysname\ speeds up steps $1.30\times$ ($1.26\times$ TTFT), while on 128 GH200 GPUs \sysname-Quorum cuts traffic $39.3\times$ with $4.29\times$ speedup. Anthropic Claude and Google Gemini assisted with the code, text, and figures of this paper.

\bibliographystyle{ACM-Reference-Format}
\bibliography{refs}

\vspace*{3pt}
\end{document}